\documentclass[preprint,review,12pt]{elsarticle}
\usepackage[margin=2.5cm]{geometry}

\usepackage{amssymb}
\usepackage{amsmath}
\usepackage{amsthm}
\usepackage{soul}
\usepackage{color}
\usepackage{multirow}
\usepackage{booktabs}
\usepackage{siunitx}
\usepackage[section]{placeins}

\begin{document}

\begin{frontmatter}

\title{Spatial Oscillations of Temperature-Modulation Amplitude in Periodically Heated Semiconductor Heterojunctions}

\author[1]{Milad Mozafarifard\corref{cor1}}
\ead{mmozafarifard@unr.edu}
\author[1]{Milad Nasiri}
\author[1]{Lei Cao}
\author[1]{Yan Wang\corref{cor1}}
\ead{yanwang@unr.edu}
\cortext[cor1]{Corresponding authors}
\affiliation[1]{organization={Department of Mechanical Engineering, University of Nevada, Reno},
            city={Reno},
            postcode={89557}, 
            state={NV},
            country={USA}}

\begin{abstract}
Periodic thermal excitation probes phonon transport on timescales comparable to carrier relaxation and flight across nanoscale layers, where interfaces modify both transmitted and reflected energy populations. We investigate the resulting thermal response of semiconductor film--substrate structures and superlattices using one- and two-population phonon Boltzmann transport equations (BTEs). Analytical solutions of Fourier conduction and the one-dimensional, two-stream gray BTE for finite layers provide a direct comparison with numerical simulations. At low heating frequencies, the temperature-oscillation amplitude varies smoothly with depth and exhibits interfacial temperature jumps. As the heating frequency increases, the BTE predicts spatially alternating amplitude maxima and minima, in contrast to the monotonic attenuation obtained from Fourier conduction. The analytical solution identifies the mechanism as phase-dependent superposition of counter-propagating phonon energy populations, of which the directional amplitudes and accumulated phase jointly determine the location and visibility of the extrema. The effect is governed by modulation frequency, film thickness, mean free path, and interface-mediated reflection. Coupled acoustic--optical BTE calculations further reveal mode-dependent attenuation and nonequilibrium energy redistribution, while superlattice simulations show how successive interfaces and layer spacing shape the depth over which the modulated response persists. These results establish a kinetic framework for understanding rapidly modulated heat transport in layered semiconductors.

\end{abstract}

\end{frontmatter}


\section{Introduction}
\label{sec:introduction}

The thermal response of layered materials depends on how energy carriers redistribute an imposed thermal disturbance within each constituent and across their interfaces. This question is central to semiconductor heterostructures, nanoscale heat spreaders, multilayer coatings, and laser-excited devices, where the heating duration can be comparable to microscopic carrier relaxation and transit times. Periodic surface excitation is particularly informative: changing the modulation frequency alters the temporal window over which carriers propagate and exchange energy while the geometry remains fixed. Frequency- and time-domain thermoreflectance have used this principle to infer film thermal properties and buried-interface conductance, while ultrafast laser studies have motivated kinetic descriptions beyond local-equilibrium diffusion~\cite{cahill2004analysis,schmidt2010characterization,jiang2018tutorial, MOZAFARIFARD2027134261, qiu1994femtosecond}.

For a homogeneous semi-infinite solid, Fourier conduction predicts that the amplitude of a harmonic thermal disturbance decays over the penetration depth $\delta_{\mathrm F}=\sqrt{2D/\omega_H}$, where $D$ is thermal diffusivity and $\omega_H$ is the angular heating frequency. This familiar result follows from a locally equilibrated temperature field and an instantaneous relation between heat flux and temperature gradient. Frequency-dependent thermoreflectance measurements have, however, provided evidence of contributions from phonons whose mean free paths exceed the nominal thermal length scale~\cite{regner2013broadband,wilson2014anisotropic}. Nonlocal BTE-based analyses by Koh \emph{et al.} and Yang and Dames established how periodic excitation, phonon lifetimes, and phase lag affect the inferred conductivity and thermal response of homogeneous media~\cite{koh2014nonlocal,PhysRevB.91.165311}. A recent study extended periodic-heating BTE calculations to acoustic--optical nonequilibrium over a broad frequency range~\cite{mozafarifard2026frequency}. These advances motivate a corresponding examination of layered solids, in which reflected and transmitted populations interact with the time-dependent excitation.

An interface creates an additional kinetic boundary through contrasts in phonon dispersion, group velocity, and available transmission channels. Classical acoustic- and diffuse-mismatch approaches provide useful pictures of interfacial transmission, and subsequent BTE, molecular-dynamics, and experimental investigations have established the role of spectral mismatch, interfacial structure, and near-interface nonequilibrium in thermal boundary conductance~\cite{PhysRevB.57.14958,10.1115/1.4004429,prb2019interface,prm2024nonequilibrium}. In particular, Han and Lee found that interfacial nonequilibrium introduces substantial additional thermal resistance and material-dependent relaxation lengths extending beyond the geometrically sharp boundary~\cite{prm2024nonequilibrium}. Mode-resolved experiments have begun to directly visualize this redistribution: vibrational electron microscopy has mapped nonequilibrium phonon occupations and modal-temperature variations across an AlN/SiC interface~\cite{liu2025electronmicroscopy}. Together, these developments show that a single interfacial temperature discontinuity provides an aggregate measure of a richer, spatially evolving transport process.

Most conventional characterizations of thermal boundary conductance concern steady transport or heating conditions for which local relaxation enables a boundary conductance to be used together with Fourier diffusion. Under rapidly varying excitation, the response can additionally depend on the flight time between the heat source and the interface, the phase acquired by carriers traveling in opposite directions, and the relaxation of the transmitted population after it enters the receiving material. The substrate and interface therefore form a coupled dynamic system whose temperature response cannot be inferred from the steady resistance alone. More generally, interface-mediated changes in the phonon spectrum and the distance needed for subsequent re-equilibration have been highlighted in recent work on spectral heat-flux redistribution~\cite{cui2025spectral}. Investigating these processes under periodic excitation provides a distinct complement to steady-state descriptions of interfacial resistance.

Superlattices introduce repeated interfaces and a second controllable geometric scale, the layer period. Earlier theoretical and experimental studies established period-dependent lattice thermal conductivity and the competition between propagating and scattered phonon contributions in periodic multilayers~\cite{simkin2000minimum,luckyanova2012coherent,ravichandran2014crossover}. Studies of periodic and aperiodic multilayers further revealed sensitivity to structural sequence, interface mixing, and the development of microscopic phonon coherence~\cite{wang2014decomposition,wang2015optimization,maranets2025development,maranets2025mixing,nasiri2025evolution}. Coherence-related localization signatures have also been investigated in disordered superlattices using transport experiments and atomistic modeling~\cite{luckyanova2018localization,wu2025disordered}. Under harmonic heating, repeated interfaces introduce a related but conceptually distinct problem: the accumulated phase of a \emph{temperature modulation} carried by nonequilibrium phonon populations. The phase-dependent superposition of such classical energy perturbations can be studied within a semiclassical direction-resolved BTE without invoking coherent superposition of phonon wavefunctions.

A second dimension of the problem is nonequilibrium between phonon branches. Acoustic phonons generally travel farther and transport energy more effectively than optical phonons, whereas optical branches can contribute substantially to local heat storage. Their disparate velocities, scattering times, and interbranch energy exchange can produce different temperature amplitudes and phases during rapid excitation. Direct observations of modal nonequilibrium near nanoscale thermal hotspots and buried interfaces reinforce the importance of retaining more than one effective phonon population~\cite{liu2025electronmicroscopy}. Related studies of ultrafast electron--phonon energy exchange in layered metals have likewise illustrated how interfacial structure and finite interpopulation relaxation times shape transient heat redistribution~\cite{10.1063/1.4941347,MOZAFARIFARD2023123759,MOZAFARIFARD2026111509}.

The combined roles of periodic excitation, direction-dependent propagation, interfacial scattering, and phonon-mode nonequilibrium remain an important frontier for understanding transient heat transport in multilayer semiconductors. Of particular interest is how the temperature-modulation amplitude and phase develop across a film--substrate interface, how this behavior changes as the modulation period approaches phonon relaxation and transit times, and how it evolves in structures containing multiple interfaces. These questions are investigated here using Si/Ge bilayers and finite superlattices as model systems. In this work, we first establish an analytical benchmark for Fourier conduction and the exact one-dimensional, two-stream gray BTE, then examine the frequency and mean-free-path dependence of the numerically resolved response. Coupled acoustic--optical BTE calculations provide a mode-resolved extension, and multilayer superlattice simulations establish how repeated interfaces and layer spacing shape the dynamic response. 

\section{Numerical methodology}
\label{sec:method}
\subsection{Geometry, thermal excitation, and observables}

\begin{figure}[t]
\centering
\includegraphics[width=0.78\linewidth]{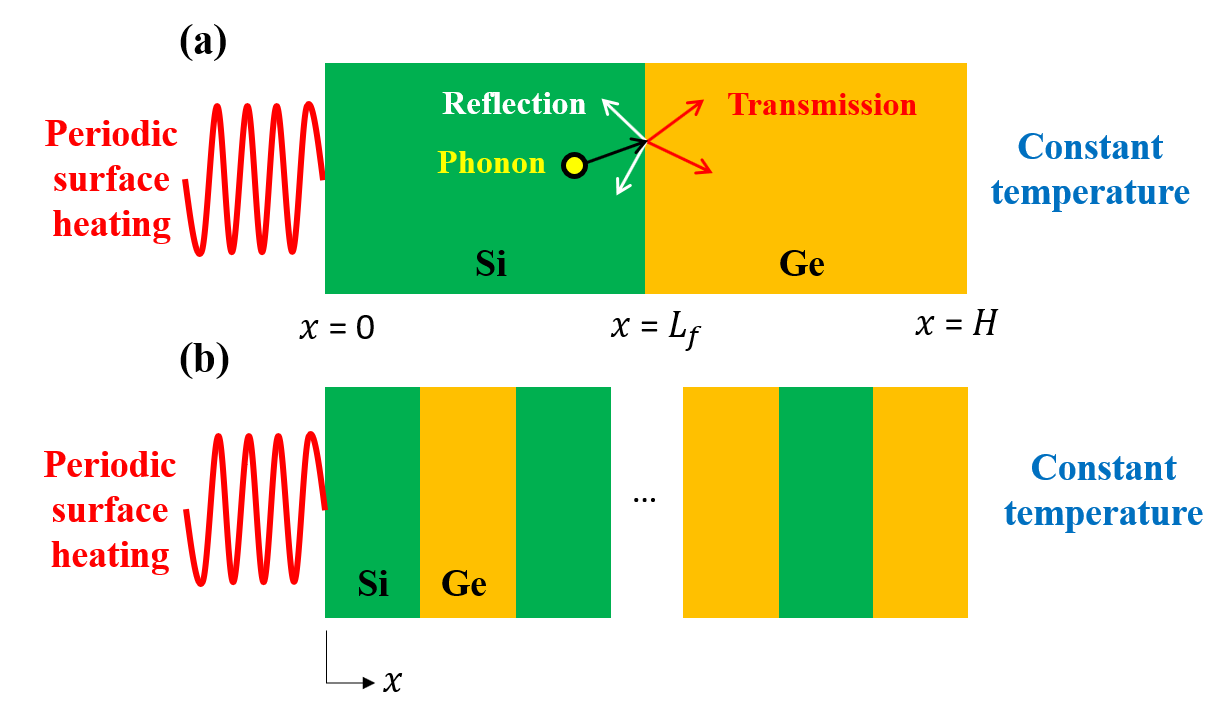}
\caption{Model configurations subjected to periodic surface heating: (a) a film on a finite substrate and (b) an alternating semiconductor superlattice. The excitation is applied at $x=0$, while the opposite thermal reservoir is maintained at $T_0$. Transport is considered normal to the interfaces.}
\label{fig:Schematic_periodic}
\end{figure}

Figure~\ref{fig:Schematic_periodic} shows the finite film--substrate and alternating multilayer geometries. The transport coordinate $x$ is normal to the interfaces, with the heated film surface at $x=0$ and the opposite external boundary at $x=H$. The bilayer has film and substrate thicknesses $L_f$ and $L_s$, respectively, so that $H=L_f+L_s$. In the multilayer calculations, Si and Ge layers alternate along the heat-flow direction. A prescribed interfacial conductance relates the local interfacial temperature discontinuity to the heat flux crossing each interface, ensuring that heat flux is continuous across the interface.

Initially the structure is at a uniform reference temperature $T_0=30$~K. The film-side thermal reservoir is driven sinusoidally, $T_{\mathrm{hot}}(t)=T_0+\Delta T\sin(\omega_Ht)$, and the opposite reservoir remains at $T_0$. Here $\omega_H$ is the angular heating frequency and $\Delta T$ is the imposed modulation amplitude. In the BTE calculations, the reservoir temperatures specify the respective \emph{incoming} directional populations. We examine the periodic steady state after the initial transient, using the amplitude of the local temperature oscillation, $A(x)$, and the corresponding forward- and backward-population amplitudes to characterize heat penetration and interfacial nonequilibrium. The studied heating frequencies are $\omega_H=0.001$, 0.01, 0.1, 1, and 10~rad/ps, with the corresponding results shown where relevant.

\subsection{Single-population D1Q2 phonon BTE}\label{sec:1T-BTE}

Phonon transport is described using the relaxation-time Boltzmann transport equation
\begin{equation}
\frac{\partial e}{\partial t}+\boldsymbol v\cdot\boldsymbol\nabla e=-\frac{e-e^0}{\tau},
\label{eqn:1T-BTE}
\end{equation}
where $e$ and $e^0$ are the phonon energy density and its local-equilibrium counterpart, $\boldsymbol v$ is the group velocity, and $\tau$ is the relaxation time. The one-dimensional, two-stream (D1Q2) approximation retains populations $e_+$ and $e_-$ moving at velocities $+v$ and $-v$. In each homogeneous layer, the equilibrium deviational energy is shared equally between directions, $e_\pm^0=C(T-T_0)/2$, with $C$ the volumetric heat capacity and $T-T_0=(e_++e_-)/C$ for deviational variables.

A streaming--relaxation lattice-Boltzmann update for each direction $\alpha\in\{-1,+1\}$ is written
\begin{equation}
e_{\alpha}(x+\alpha v\Delta t,t+\Delta t)
=(1-\Omega)e_{\alpha}(x,t)+\Omega e_{\alpha}^0(x,t),\qquad
\Omega=\frac{\Delta t}{\tau},
\label{eqn:d_1T_BTE}
\end{equation}
where $\Delta x=v\Delta t$ is the streaming distance in a time step. The local heat flux is $q=v(e_+-e_-)$ and the energy-equivalent local temperature follows from the sum of both populations. The material parameters are summarized in Table~\ref{tab:phonon_properties_single}. For this strictly one-dimensional two-stream model, the associated bulk thermal conductivity is $k=Cv^2\tau$, while the mean free path is $\Lambda=v\tau$.

\begin{table}[t]
\centering
\caption{Gray phonon parameters used for the film and substrate in the one-population BTE model~\cite{PhysRevB.57.14958}.}
\label{tab:phonon_properties_single}
\small
\setlength{\tabcolsep}{7pt}
\begin{tabular}{lccc}
\toprule
Material & Group velocity (m/s) & Relaxation time (ps) & $C$ ($\times 10^{6}$ J/m$^3$K)\\
\midrule
Si (film) & 6400 & 6.53 & 1.66 \\
Ge (substrate) & 3900 & 7.18 & 1.67 \\
\bottomrule
\end{tabular}
\end{table}

For the gray bilayer benchmark, the interface is represented by a conductance $G=2.438\times10^{9}$~W/(\,m$^2$\,K), with interfacial resistance $R=1/G$. The relation $T_f(L_f^-)-T_s(L_f^+)=q_L/G$ is applied together with heat-flux continuity. The analytical counterpart of this model, including the thermalizing half-range boundary conditions, is developed in Section~\ref{sec:het_analytical}.

\subsection{Coupled acoustic--optical phonon BTE}

To describe modal nonequilibrium, each material is represented by acoustic ($a$) and optical ($o$) phonon populations with separate temperatures, heat capacities, velocities, and relaxation times. Their coupled transport equations are
\begin{subequations}\label{eqn:2T-BTE}
\begin{align}
\frac{\partial e_a}{\partial t}+\boldsymbol v_a\cdot\boldsymbol\nabla e_a
&=-\frac{e_a-e_a^0}{\tau_a}-g_{pp}(T_a-T_o),\label{eqn:2T-BTE-a}\\
\frac{\partial e_o}{\partial t}+\boldsymbol v_o\cdot\boldsymbol\nabla e_o
&=-\frac{e_o-e_o^0}{\tau_o}+g_{pp}(T_a-T_o),\label{eqn:2T-BTE-b}
\end{align}
\end{subequations}
where $g_{pp}$ is the volumetric acoustic--optical energy-exchange coefficient. The exchange terms are equal and opposite, so they redistribute energy between branches while conserving their combined energy. For each population the D1Q2 equilibrium energy density is $e_{m,\alpha}^0=C_m(T_m-T_0)/2$, where $m=a,o$, $\alpha=\pm1$, and $T_m-T_0=(e_{m,+}+e_{m,-})/C_m$.

The corresponding discrete updates are
\begin{subequations}\label{eqn:2T-d-BTE}
\begin{align}
e_{a,\alpha}(x+\alpha v_a\Delta t,t+\Delta t)
&=(1-\Omega_a)e_{a,\alpha}+\Omega_a e_{a,\alpha}^0
-\frac{g_{pp}\Delta t}{2}(T_a-T_o),\label{eqn:2T-d-BTE-a}\\
e_{o,\alpha}(x+\alpha v_o\Delta t,t+\Delta t)
&=(1-\Omega_o)e_{o,\alpha}+\Omega_o e_{o,\alpha}^0
+\frac{g_{pp}\Delta t}{2}(T_a-T_o),\label{eqn:2T-d-BTE-b}
\end{align}
\end{subequations}
where the right-hand-side populations are evaluated at $(x,t)$, $\Omega_m=\Delta t/\tau_m$, and the propagation distance of population $m$ in one time step is $\Delta x_m=v_m\Delta t$ ~\cite{MOZAFARIFARD2024125910}. The factors of $1/2$ distribute the acoustic--optical exchange equally over the two directional populations. Both phonon groups are driven by the hot thermalizing reservoir and exchange energy in the interior. Table~\ref{tab:phonon_properties} lists the acoustic and optical model parameters.

\begin{table}[htbp]
\centering
\caption{Phonon properties of Si and Ge for the acoustic and optical modes in the two-population phonon BTE model ~\cite{10.1115/1.4004429, 10.1115/1.3211853, wilson2013two}.}
\label{tab:phonon_properties}
\small
\setlength{\tabcolsep}{4pt}
\resizebox{\textwidth}{!}{%
\begin{tabular}{lcccccccc}
\toprule
\multirow{2}{*}{Material}
& \multicolumn{2}{c}{Group velocity (m/s)}
& \multicolumn{2}{c}{Relaxation time (ps)}
& \multicolumn{2}{c}{\shortstack{Volumetric heat capacity\\($\times 10^{6}$ J/m$^{3}$K)}}
& \multirow{2}{*}{\shortstack{Phonon--phonon coupling factor\\($\times 10^{14}$ W/m$^{3}$K)}} \\
\cmidrule(lr){2-3} \cmidrule(lr){4-5} \cmidrule(lr){6-7}
& Acoustic & Optical & Acoustic & Optical & Acoustic & Optical & \\
\midrule
Si & 5900 & 1500 & 5.43 & 1.5 & 0.6  & 1.06 & 4.0 \\
Ge & 3200 & 900  & 6.2  & 1.1 & 0.67 & 1.0  & 2.0 \\
\bottomrule
\end{tabular}}
\end{table}

The spatial profiles reported below are the steady-periodic amplitudes of the acoustic, optical, and directional energy-equivalent temperatures. This decomposition permits separation of propagation-controlled attenuation from local energy exchange between the branches.

\section{Analytical Fourier and D1Q2 gray-BTE solutions for finite layers}\label{sec:het_analytical}

To establish an analytical basis for the subsequent numerical results, we derive the harmonic response of a finite film--substrate structure using both Fourier conduction and the exact continuous-time D1Q2 gray BTE. The latter is the kinetic counterpart of the one-population numerical model in Section~\ref{sec:1T-BTE}. We note that there have been several prior analytical BTE studies on periodic heating in semi-infinite, homogeneous media ~\cite{koh2014nonlocal,PhysRevB.91.165311,10.1063/1.4984202}, which did not consider the effect of interface attenuation on thermal response. Herein, we consider a film
of thickness $L_f$ on a substrate layer of thickness $L_s$, with total thickness
$H=L_f+L_s$. The interface lies at $x=L_f$ and has thermal conductance
$G$ ($R=1/G$). A sinusoidal thermal excitation of angular frequency
$\omega_H$ is applied at the film-side boundary, while the substrate-side boundary
is connected to an unmodulated thermal reservoir. The solutions represent the periodic steady state following decay of the initial transient.

For both the film and the substrate ($j=f,s$), let $C_j$, $v_j$, and $\tau_j$ denote the gray
volumetric heat capacity, group velocity, and phonon relaxation time. The associated
MFP, bulk thermal conductivity, and thermal diffusivity
are
\begin{equation}
\Lambda_j=v_j\tau_j,\qquad
k_j=C_jv_j^2\tau_j,\qquad D_j=k_j/C_j=v_j^2\tau_j.
\label{eq:het_properties}
\end{equation}

We represent the temperature and heat
flux perturbations as
\begin{equation}
T_j(x,t)-T_0=\operatorname{Im}\!\left[\Theta_j(x)e^{i\omega_Ht}\right],
\qquad
q_j(x,t)=\operatorname{Im}\!\left[Q_j(x)e^{i\omega_Ht}\right],
\label{eq:het_harmonic}
\end{equation}
so the local temperature-oscillation amplitude is
$A_j(x)=|\Theta_j(x)|$ and its phase is $\phi_j(x)=\arg\Theta_j(x)$.
The interface conditions are continuity of heat flux and an interfacial
temperature jump,
\begin{equation}
Q_f(L_f^-)=Q_s(L_f^+)=Q_L,\qquad
\Theta_f(L_f^-)-\Theta_s(L_f^+)=RQ_L.
\label{eq:het_interface}
\end{equation}
Consistent with the model interface law, $R$ is taken to be real and independent of heating frequency. 

\subsection{Fourier heat-conduction solution}
\label{sec:het_fourier}

Fourier conduction satisfies the energy equation and constitutive relation
\begin{equation}
C_j\frac{\partial T_j}{\partial t}
=k_j\frac{\partial^2T_j}{\partial x^2},\qquad
q_j=-k_j\frac{\partial T_j}{\partial x}.
\label{eq:het_fourier_pde}
\end{equation}
Substitution of Eq.~\eqref{eq:het_harmonic} gives the ordinary differential
equation
\begin{equation}
\frac{d^2\Theta_j^{\mathrm F}}{dx^2}-\gamma_j^2\Theta_j^{\mathrm F}=0,
\quad Q_j^{\mathrm F}=-k_j\frac{d\Theta_j^{\mathrm F}}{dx},
\quad \gamma_j=\sqrt{\frac{i\omega_HC_j}{k_j}}=
\frac{1+i}{\delta_{\mathrm F,j}},
\label{eq:het_fourier_ode}
\end{equation}
where $\delta_{\mathrm F,j}=\sqrt{2D_j/\omega_H}$ is the Fourier thermal
penetration depth. The general solution in a homogeneous layer comprises
$\exp(\pm\gamma_jx)$, or equivalently hyperbolic sine and cosine functions.
For the finite substrate layer, with $\Theta_H=\Theta_s(H)$ and $Q_H=Q_s(H)$, we can obtain
\begin{equation}
\begin{aligned}
\Theta_s^{\mathrm F}(x)&=\Theta_H\cosh[\gamma_s(H-x)]
+\frac{Q_H}{k_s\gamma_s}\sinh[\gamma_s(H-x)],\\
Q_s^{\mathrm F}(x)&=k_s\gamma_s\Theta_H\sinh[\gamma_s(H-x)]
+Q_H\cosh[\gamma_s(H-x)].
\end{aligned}
\label{eq:het_fourier_substrate}
\end{equation}
Writing $Y_j^{\mathrm F}=k_j\gamma_j$, Eq.~\eqref{eq:het_interface}
then fixes the film-side state at $x=L_f$. With
$Z_{\mathrm{in}}^{\mathrm F}\equiv\Theta_f^{\mathrm F}(L_f^-)/Q_L$,
the film solution is
\begin{equation}
\Theta_f^{\mathrm F}(x)=Q_L\left\{
Z_{\mathrm{in}}^{\mathrm F}\cosh[\gamma_f(L_f-x)]
+\frac{\sinh[\gamma_f(L_f-x)]}{Y_f^{\mathrm F}}\right\}.
\label{eq:het_fourier_film}
\end{equation}
The complex impedance $Z_{\mathrm{in}}^{\mathrm F}$ and unknown $Q_L$ are
determined explicitly from the external boundary conditions below, after
the equivalent BTE expressions are introduced.

\subsection{Exact D1Q2 gray-BTE solution}
\label{sec:het_d1q2}

In the single-phonon D1Q2 model, the forward- and backward-propagating
deviational energy densities, $e_+$ and $e_-$, obey
\begin{equation}
\frac{\partial e_\pm}{\partial t}
\pm v_j\frac{\partial e_\pm}{\partial x}
=-\frac{e_\pm-C_j\vartheta_j/2}{\tau_j},\qquad
\vartheta_j\equiv T_j-T_0=\frac{e_++e_-}{C_j}.
\label{eq:het_d1q2}
\end{equation}
The energy flux is $q_j=v_j(e_+-e_-)$; hence adding and subtracting the
two directional equations gives, without an angular closure,
\begin{equation}
C_j\frac{\partial\vartheta_j}{\partial t}
+\frac{\partial q_j}{\partial x}=0,
\qquad
\tau_j\frac{\partial q_j}{\partial t}+q_j
=-k_j\frac{\partial\vartheta_j}{\partial x}.
\label{eq:het_moments}
\end{equation}
Eliminating the flux yields the hyperbolic heat equation
\begin{equation}
\tau_j\frac{\partial^2\vartheta_j}{\partial t^2}
+\frac{\partial\vartheta_j}{\partial t}
=D_j\frac{\partial^2\vartheta_j}{\partial x^2}.
\label{eq:het_hyperbolic}
\end{equation}
Applying Eq.~\eqref{eq:het_harmonic}
to Eq.~\eqref{eq:het_moments} gives
\begin{equation}
\frac{d^2\Theta_j^{\mathrm B}}{dx^2}-\kappa_j^2\Theta_j^{\mathrm B}=0,\quad Q_j^{\mathrm B}=-K_j(\omega_H)\frac{d\Theta_j^{\mathrm B}}{dx},
\quad K_j(\omega_H)=\frac{k_j}{1+i\omega_H\tau_j},
\label{eq:het_bte_ode}
\end{equation}
with
\begin{equation}
\kappa_j^2=\frac{i\omega_H(1+i\omega_H\tau_j)}{D_j},
\qquad \operatorname{Re}(\kappa_j)>0.
\label{eq:het_kappa}
\end{equation}
The Fourier and D1Q2 solutions thus share the same hyperbolic-function form, with $k_j$ and $\gamma_j$ replaced by the complex conductivity $K_j(\omega_H)$ and wave number $\kappa_j$ in the BTE formulation. Finite relaxation time changes both the attenuation and spatial phase accumulation.

\subsection{Finite-layer boundary conditions}
\label{sec:het_closed}

For Fourier conduction we impose the prescribed local temperatures
$\Theta_f^{\mathrm F}(0)=\Delta T$ and $\Theta_s^{\mathrm F}(H)=0$.
For the D1Q2 BTE, both outer boundaries are thermalizing phonon reservoirs:
for the heated reservoir with harmonic amplitude $\Delta T$,
the incoming forward-moving population satisfies
$e_+(0)=C_f\Delta T/2$ in complex-amplitude form. The cold reservoir at
$x=H$ injects no oscillating backward population, $e_-(H)=0$.
Using the directional amplitudes
\begin{equation}
\Theta_{j,\pm}=\Theta_j\pm\frac{Q_j}{C_jv_j},
\label{eq:het_directional}
\end{equation}
the thermalizing BTE boundary conditions become
\begin{equation}
\Theta_f^{\mathrm B}(0)+h_f^{\mathrm B}Q_f^{\mathrm B}(0)=\Delta T,\qquad
\Theta_s^{\mathrm B}(H)-h_s^{\mathrm B}Q_s^{\mathrm B}(H)=0,\qquad
h_j^{\mathrm B}=(C_jv_j)^{-1}.
\label{eq:het_reservoir_bc}
\end{equation}
These conditions specify the incoming directional energy populations,
whereas Fourier conduction prescribes the local material temperatures at the two outer surfaces. 

The Fourier and BTE boundary-value problems can be solved with the common notation
\begin{equation}
(g_j,\mathcal K_j,Y_j)=
\begin{cases}
(\gamma_j,k_j,k_j\gamma_j),&\text{Fourier},\\
(\kappa_j,K_j,K_j\kappa_j),&\text{D1Q2 BTE}.
\end{cases}
\label{eq:het_common}
\end{equation}
In the expressions that follow, the boundary coefficient is model-dependent:
\begin{equation}
h_j=\begin{cases}
0,&\text{Fourier (prescribed local temperature)},\\
(C_jv_j)^{-1},&\text{D1Q2 BTE (thermalizing reservoir)}.
\end{cases}
\label{eq:het_h_choice}
\end{equation}
In the finite substrate define
\begin{equation}
\begin{aligned}
\mathcal V_s&=\cosh(g_sL_s)+h_sY_s\sinh(g_sL_s),\\
Z_s&=\frac{h_s\cosh(g_sL_s)+Y_s^{-1}\sinh(g_sL_s)}{\mathcal V_s},\\
Z_{\mathrm{in}}&=R+Z_s.
\end{aligned}
\label{eq:het_impedances}
\end{equation}
In this unified notation the cold-side condition gives $\Theta_H=h_sQ_H$, so
$Q_L=Q_H\mathcal V_s$ and
$\Theta_s(L_f^+)=Z_sQ_L$. The interface then gives
$\Theta_f(L_f^-)=Z_{\mathrm{in}}Q_L$. The solution in the film, together
with the accompanying flux, is
\begin{equation}
\begin{aligned}
\Theta_f(x)&=Q_L\left\{Z_{\mathrm{in}}\cosh[g_f(L_f-x)]
+Y_f^{-1}\sinh[g_f(L_f-x)]\right\},\\
Q_f(x)&=Q_L\left\{Y_fZ_{\mathrm{in}}\sinh[g_f(L_f-x)]
+\cosh[g_f(L_f-x)]\right\}.
\end{aligned}
\label{eq:het_film_general}
\end{equation}
Introducing the dimensionless load $\beta=Y_fZ_{\mathrm{in}}$ and
normalization denominator
\begin{equation}
\mathcal D=(\beta+h_fY_f)\cosh(g_fL_f)
+(1+h_fY_f\beta)\sinh(g_fL_f),
\label{eq:het_denominator}
\end{equation}
The heated boundary fixes $Q_L=Y_f\Delta T/\mathcal D$.
The temperature profiles are
\begin{equation}
\frac{\Theta_f(x)}{\Delta T}=
\frac{\beta\cosh[g_f(L_f-x)]+\sinh[g_f(L_f-x)]}{\mathcal D},
\quad 0\leq x\leq L_f,
\label{eq:het_closed_film}
\end{equation}
\begin{equation}
\begin{aligned}
\frac{\Theta_s(x)}{\Delta T}
&=\frac{Y_f}{\mathcal D\,\mathcal V_s}
\left\{h_s\cosh[g_s(H-x)]
+\frac{\sinh[g_s(H-x)]}{Y_s}\right\},\\
&\hspace{5em}L_f\leq x\leq H.
\end{aligned}
\label{eq:het_closed_sub}
\end{equation}

The oscillation amplitudes are
$A_f(x)=|\Theta_f(x)|$ and $A_s(x)=|\Theta_s(x)|$.

The interface flux-jump law is also consistent with a gray elastic
transmission model. If $\mathcal T_f$ and $\mathcal T_s$ denote the
film-to-substrate and substrate-to-film transmission probabilities, then
$G_{\mathrm{tr}}=C_fv_f\mathcal T_f/2=C_sv_s\mathcal T_s/2$ and
\begin{equation}
R=G_{\mathrm{tr}}^{-1}-(C_fv_f)^{-1}-(C_sv_s)^{-1}.
\label{eq:het_interface_transmission}
\end{equation}

\subsection{Frequency-dependent amplitudes: comparison with one-phonon simulations}
\label{sec:het_results}

Equations~\eqref{eq:het_closed_film} and \eqref{eq:het_closed_sub}
provide the periodic temperature profiles in both layers, with the two models
using their respective external boundary conditions in Eq.~\eqref{eq:het_h_choice}. We evaluate these expressions with $L_f=L_s=100$~nm and the same material parameters as the one-phonon simulations summarized in Table~\ref{tab:phonon_properties_single}. The thermalizing-reservoir excitation amplitude is $\Delta T=8$~K. The resulting mean free paths are $\Lambda_f=41.79$~nm and $\Lambda_s=28.00$~nm, corresponding to $L_f/\Lambda_f=2.39$ and $L_s/\Lambda_s=3.57$.

\begin{figure}
    \centering
    \includegraphics[width=1\linewidth]{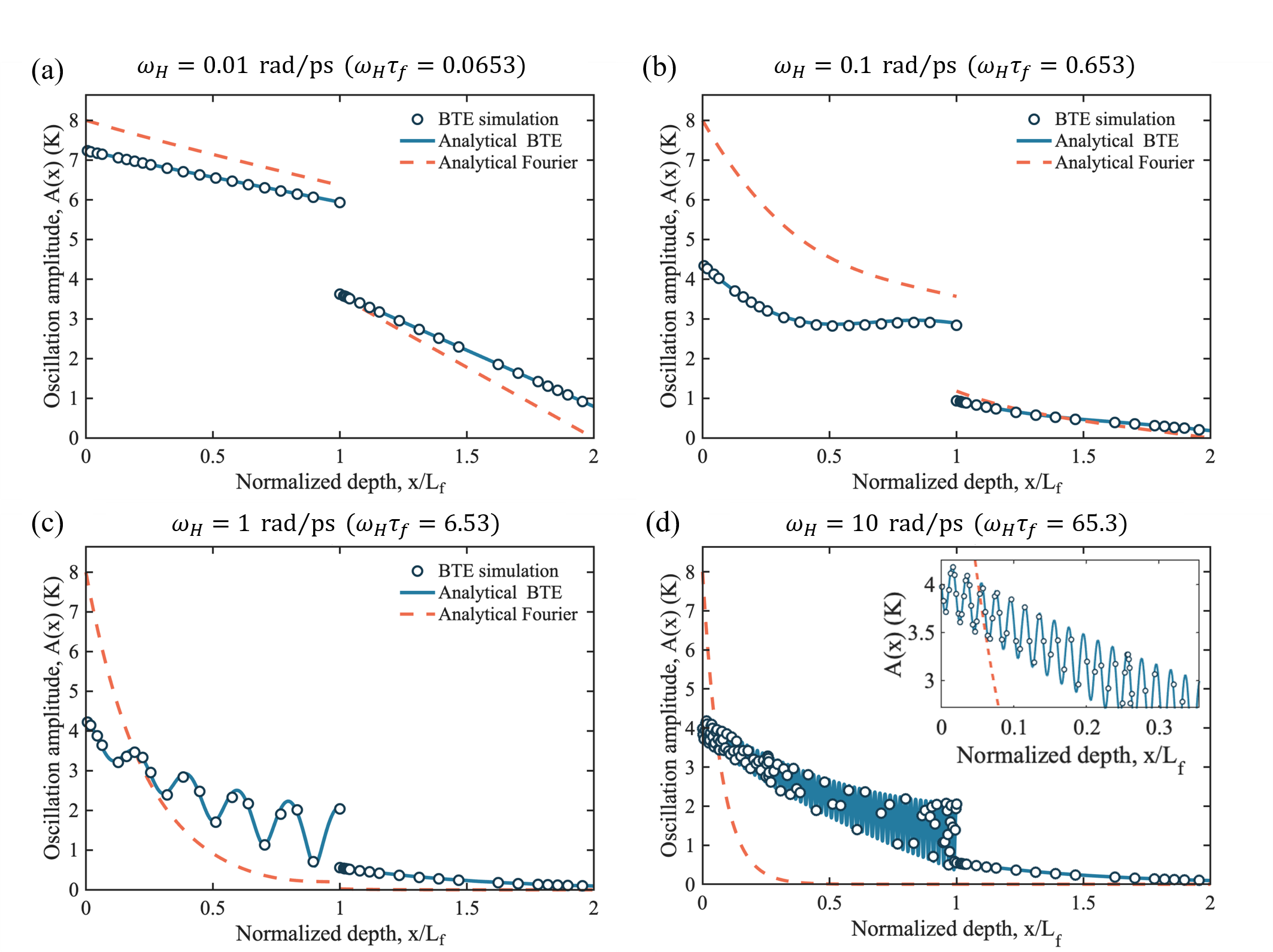}
    \caption{Temperature oscillation amplitudes in a 100-nm film on a 100-nm substrate under surface heating at (a) 0.01, (b) 0.1, (c) 1, and (d) 10 rad/ps. The inset of Panel (d) shows the zoomed-in view of the shallow region of oscillation amplitude. Symbols show one-phonon BTE simulation data, solid lines represent analytical BTE solutions, and dashed lines are Fourier solutions.}
    \label{fig:bte_compare}
\end{figure}

The oscillation amplitude $A(x)=|\Theta(x)|$ is compared against the
one-phonon numerical results at
$\omega_H=$ 0.01, 0.1, 1, and 10~rad/ps in
Fig.~\ref{fig:bte_compare}. The analytical BTE predictions closely reproduce the one-population numerical results and reveal a progressive change in spatial behavior. At $0.01$~rad/ps [Fig.~\ref{fig:bte_compare}(a)], corresponding to a slowly varying surface heating at $\omega_H\tau_f=0.0653$, the temperature-oscillation amplitudes decrease smoothly through the two layers, with a finite jump at the interface.  The conventional Fourier results differ somewhat even in this regime because the prescribed local-temperature condition and the BTE half-range thermalizing condition impose different contact temperature jumps. At $0.1$~rad/ps ($\omega_H\tau_f=0.653$; Fig.~\ref{fig:bte_compare}(b)), the modulated response becomes more strongly attenuated, while the film-side profile develops a relatively broad shoulder before the interface. This increasingly reflects the finite response time of the directional populations.

At $1$~rad/ps ($\omega_H\tau_f=6.53$), BTE predicts several alternating maxima and minima in $A_f(x)$, superimposed on an
overall decrease in its envelope, within the film, as shown in Fig.~\ref{fig:bte_compare}(c).  At $10$~rad/ps ($\omega_H\tau_f=65.3$), as shown in Fig.~\ref{fig:bte_compare}(d), we observe much more rapid spatial modulation, whereas Fourier conduction yields strong near-surface attenuation without such interior oscillations.

The distinction between the Fourier and BTE amplitude profiles follows directly from their respective governing equations. Defining $\mathcal E_f=|\Theta_f^{\mathrm F}|^2$
and using Eq.~\eqref{eq:het_fourier_ode}, one obtains
\begin{equation}
\frac{d^2\mathcal E_f}{dx^2}
=2\left|\frac{d\Theta_f^{\mathrm F}}{dx}\right|^2\geq0,
\qquad
\left.\frac{d\mathcal E_f}{dx}\right|_{L_f^-}
=-\frac{2|Q_L|^2}{k_f}\operatorname{Re}Z_{\mathrm{in}}^{\mathrm F}<0.
\label{eq:het_fourier_monotone_updated}
\end{equation}
Here $\operatorname{Re}Z_{\mathrm{in}}^{\mathrm F}>0$ for the passive
substrate and positive interface resistance. Consequently,
$dA_f^{\mathrm F}/dx<0$ throughout the film, i.e., the oscillation amplitude monotonically decreases with depth. For the D1Q2 BTE,
$\operatorname{Re}(\kappa_f^2)=-\omega_H^2\tau_f/D_f$, so instead
\begin{equation}
\frac{d^2|\Theta_f^{\mathrm B}|^2}{dx^2}
=2\left|\frac{d\Theta_f^{\mathrm B}}{dx}\right|^2
-\frac{2\omega_H^2\tau_f}{D_f}|\Theta_f^{\mathrm B}|^2.
\label{eq:het_bte_curvature_updated}
\end{equation}
The BTE curvature therefore allows interior extrema, whereas the Fourier result is monotonic for this passive configuration.

To identify the physical origin of the nonmonotonic temperature-oscillation
amplitude, we resolve the analytical D1Q2 solution into forward- and
backward-propagating phonon populations. The corresponding complex
directional temperatures are obtained from
Eq.~\eqref{eq:het_directional} and the film temperature and heat-flux
fields in Eq.~\eqref{eq:het_film_general}:
\begin{equation}
\begin{aligned}
\Theta_{f,\pm}(x)=\frac{Q_L}{Y_f}\Big\{&\beta\cosh(\kappa_f u)
+\sinh(\kappa_f u)\\
&\quad\pm\eta_f[\beta\sinh(\kappa_f u)
+\cosh(\kappa_f u)]\Big\},\\
u&=L_f-x,\qquad \eta_f=\frac{Y_f}{C_fv_f},
\end{aligned}
\label{eq:het_explicit_directional}
\end{equation}
where $Y_f$, $\beta$, and $Q_L$ are evaluated for the gray-BTE
solution. The local temperature is the arithmetic mean of the two
directional populations,
$\Theta_f=(\Theta_{f,+}+\Theta_{f,-})/2$.
Writing $\Theta_{f,\pm}=A_{f,\pm}e^{i\phi_{f,\pm}}$ and
$\Delta\phi_f=\phi_{f,+}-\phi_{f,-}$, the local oscillation amplitude
$A_f=|\Theta_f|$ obeys the exact identity
\begin{equation}
A_f^2(x)=\frac{1}{4}\left[
A_{f,+}^2(x)+A_{f,-}^2(x)
+2A_{f,+}(x)A_{f,-}(x)\cos\Delta\phi_f(x)
\right].
\label{eq:het_phase_interference_updated}
\end{equation}
The cross term quantifies the phase-dependent superposition of the two harmonic temperature fields: positive $\cos\Delta\phi_f$ promotes constructive reinforcement, whereas negative $\cos\Delta\phi_f$ promotes cancellation.
Propagation, scattering, and partial reflection at the film--substrate
interface produce counter-propagating populations with different
propagation histories, and hence a relative temporal phase that varies
with depth. The resulting alternating reinforcement and cancellation
can produce spatial maxima and minima even when the envelope of the
forward-propagating amplitude attenuates smoothly. Here, \emph{interference} refers to classical superposition of oscillatory energy-density perturbations, distinct from microscopic phonon-wave coherence~\cite{maranets2025development}.

\begin{figure*}[t]
\centering
\includegraphics[width=1\textwidth]{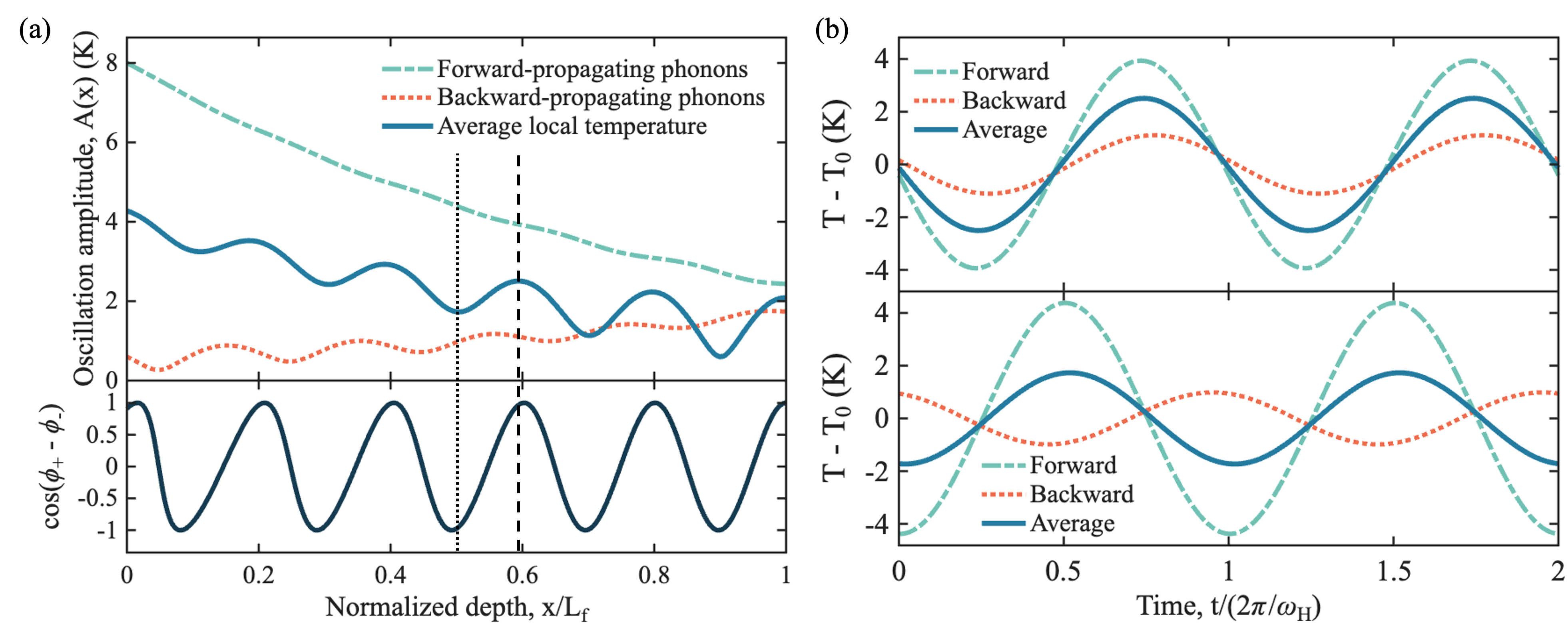}
\caption{Directional-phonon origin of the spatial modulation of local
temperature-oscillation amplitude in the 100-nm film on a 100-nm substrate at $\omega_H=1$~rad\,ps$^{-1}$. (a) Upper: oscillation amplitudes of the forward- and backward-propagating phonon populations and their average (local temperature) versus normalized film depth $x/L_f$; lower: relative-phase alignment $\cos(\phi_{f,+}-\phi_{f,-})$. The dashed line marks a local maximum at $x/L_f=0.5942$, and the dotted vertical line marks a local amplitude minimum at $x/L_f=0.5035$, of which the corresponding time-dependent directional temperature perturbations are shown in the upper (maximum) and lower (minimum) section of panel (b), respectively. In panel (b), time is normalized by the heating period $2\pi/\omega_H$. All plotted quantities are obtained from the analytical BTE solution.}
\label{fig:het_phase_1rad_updated}
\end{figure*}

Figure~\ref{fig:het_phase_1rad_updated}(a) further illustrates this mechanism
for $\omega_H=1$~rad\,ps$^{-1}$. While the amplitude of the
forward-propagating population decreases with depth, the backward
population is smaller and has a distinct spatial dependence. Their
average displays pronounced oscillations that closely follow the
alternation of $\cos\Delta\phi_f$ between positive and negative values.
The local minimum marked by the dotted line occurs at
$x/L_f=0.5035$, where
$\cos\Delta\phi_f=-0.9465$. The dashed line marks
the neighboring local maximum at $x/L_f=0.5942$, where $\cos\Delta\phi_f=0.9681$. The corresponding temperature histories in
Fig.~\ref{fig:het_phase_1rad_updated}(b) make the superposition
particularly evident: at the maximum, the two directional
oscillations are nearly in phase and their average has a relatively
large amplitude; at the minimum, they are nearly out of phase and
partially cancel, reducing the average oscillation.

It should be clarified that the exact positions of the spatial
extrema need not coincide with perfect phase alignment
($\cos\Delta\phi_f=1$) or opposition
($\cos\Delta\phi_f=-1$). Both directional amplitudes vary with depth,
so the extremum condition $dA_f^2/dx=0$ gives
\begin{equation}
A_{f,+}A_{f,+}'+A_{f,-}A_{f,-}'+\left(A_{f,+}'A_{f,-}+A_{f,+}A_{f,-}'\right)\cos\Delta\phi_f-A_{f,+}A_{f,-}\sin\Delta\phi_f\,(\Delta\phi_f)'=0,
\label{eq:het_extrema_condition}
\end{equation}
where primes denote spatial derivatives. The positions of the extrema therefore reflect the combined evolution of directional amplitudes and relative phase, rather than perfect phase alignment alone.

\begin{figure}[t]
    \centering
    \includegraphics[width=0.55\linewidth]{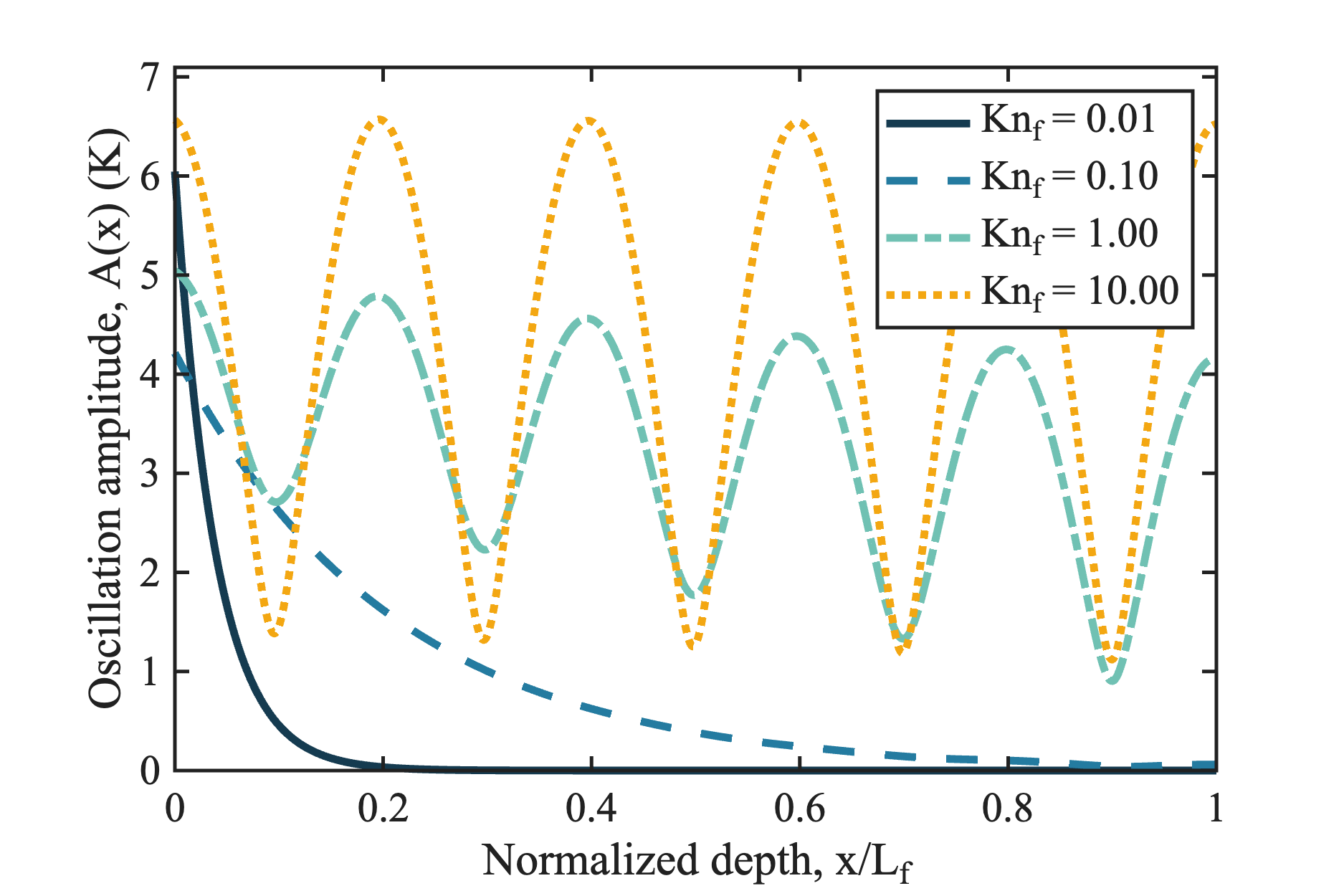}
    \caption{Effect of the film Knudsen number, $\mathrm{Kn}_f=\Lambda_f/L_f$,
    on the depth-dependent amplitude of the local temperature oscillation,
    predicted by the analytical BTE solution for a
    film--substrate structure at $\omega_H=1~\mathrm{rad/ps}$.
    The film thickness is fixed at $L_f=100~\mathrm{nm}$, and
    $\mathrm{Kn}_f=0.01$, $0.1$, $1$, and $10$ are obtained by varying the
    film phonon relaxation time (and hence its mean free path) while keeping
    the group velocity fixed. The horizontal axis is normalized by $L_f$.
    All other material and boundary parameters are held fixed.}
    \label{fig:knudsen_amplitude}
\end{figure}

To further elucidate the influence of phonon mean free path on the spatial
variation of the temperature oscillation amplitude,
Fig.~\ref{fig:knudsen_amplitude} compares the analytical gray-BTE predictions
for four film Knudsen numbers, $\mathrm{Kn}_f=\Lambda_f/L_f=0.01$, $0.1$,
$1$, and $10$, at a fixed surface heating frequency of
$\omega_H=1~\mathrm{rad/ps}$. The film thickness and phonon group velocity
are held constant, while the mean free path is varied through the phonon
relaxation time. A pronounced transition in the spatial amplitude profile
is observed with increasing $\mathrm{Kn}_f$. At $\mathrm{Kn}_f=0.01$, the
temperature oscillation amplitude decays rapidly with depth and becomes
negligible well before reaching the film--substrate interface, reflecting
strong phonon scattering. At $\mathrm{Kn}_f=0.1$, the attenuation becomes
more gradual, although the amplitude remains predominantly monotonic. In
contrast, when $\mathrm{Kn}_f$ increases to $1$ and $10$, pronounced spatial
oscillations emerge, with alternating maxima and minima extending throughout
the film. These oscillations become increasingly prominent as the mean free
path increases, indicating that reduced phonon scattering allows the
backward-propagating population reflected from the interface to retain
sufficient amplitude to interfere with the forward-propagating population.
The resulting constructive and destructive superposition produces the
observed spatial modulation of the local temperature oscillation amplitude.

The oscillation spacing remains approximately unchanged at the larger Knudsen numbers, while the modulation contrast and persistence vary appreciably. In the
high-frequency limit, the characteristic spacing between successive
amplitude maxima (or minima) is approximately
$\Delta x\simeq\pi v_f/\omega_H$, corresponding to
$\Delta x/L_f\simeq 0.20$ for the present configuration. This is
consistent with the approximately five spatial modulation periods observed
across the film. These results indicate that the spatial oscillation
pattern is governed by two complementary mechanisms: the heating frequency
and phonon group velocity primarily determine the spatial periodicity
through the accumulated propagation phase, whereas the phonon mean free
path controls the attenuation of the counter-propagating populations and
hence the visibility of their interference. At fixed $v_f$ and $\omega_H$, varying $\tau_f$ changes both $\mathrm{Kn}_f$ and $\omega_H\tau_f$; the sweep therefore captures the combined transition from strongly scattered to temporally quasiballistic dynamics.

\section{Acoustic--optical nonequilibrium in film--substrate structures}
\label{sec:two_phonon_results}

The gray-BTE solution identifies the role of directional propagation and interfacial reflection for an effective phonon population. Acoustic and optical phonons in semiconductor heterostructures additionally differ in group velocity, scattering time, heat capacity, and their rates of energy exchange. The coupled two-population BTE resolves the resulting branch-dependent thermal response. According to Table~\ref{tab:phonon_properties}, the acoustic and optical MFPs in the Si film are approximately 32.0 and 2.25~nm, respectively, and the substrate also has substantial contrast between the two phonon populations, with the MFP of acoustic and optical modes being 19.8 and 0.99~nm, respectively. These differences produce distinct transport regimes even when the same heating frequency and layer geometry are imposed on both phonon populations. Noteworthily, the acoustic population carries a longer-range oscillatory response, whereas the optical population contributes a larger fraction of the heat capacity and responds more locally to the periodic drive.

\subsection{Thin bilayer: propagation and modal redistribution}

\begin{figure}[t]
\centering
\includegraphics[width=\linewidth]{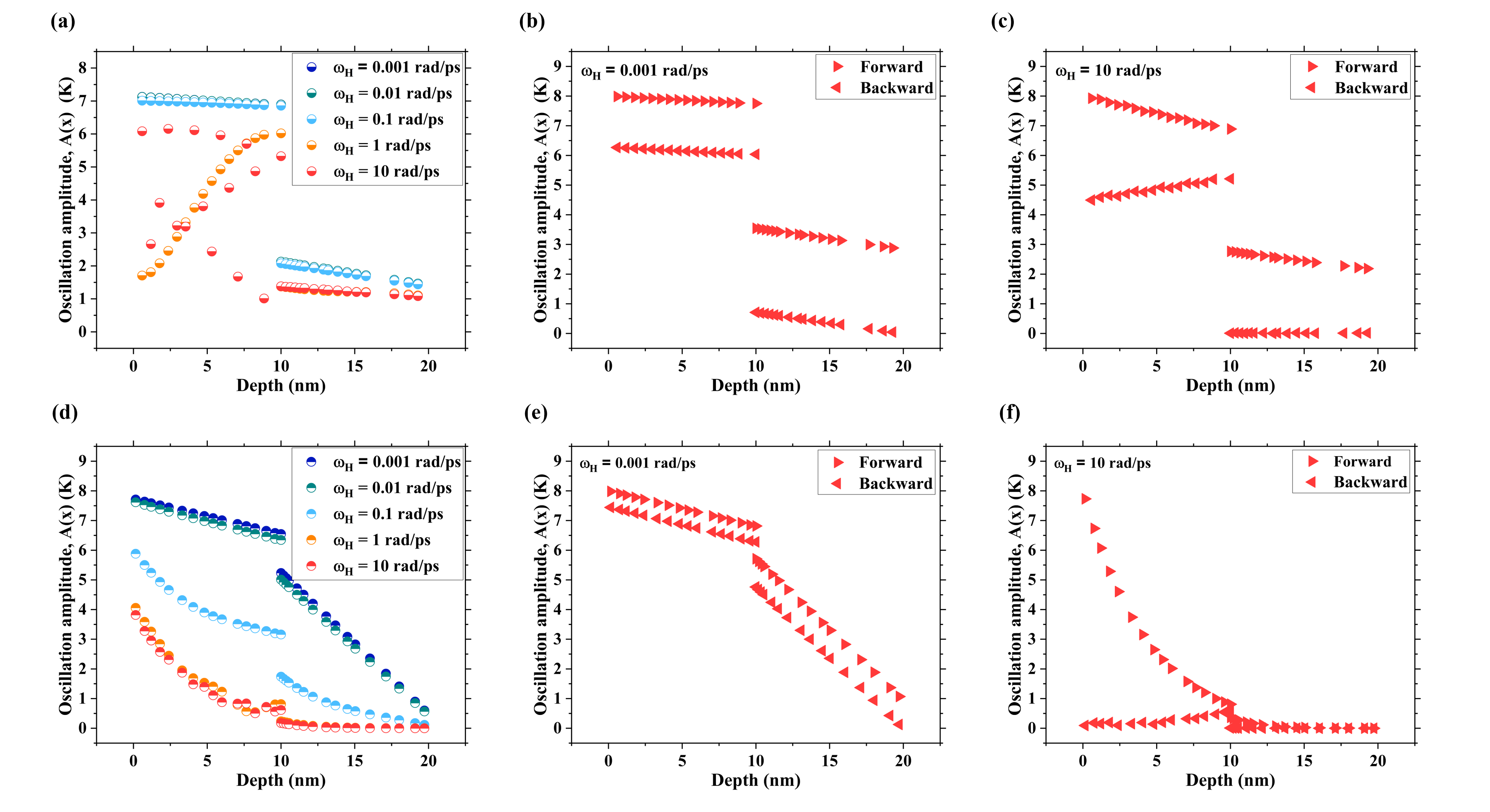}
\caption{Coupled acoustic--optical BTE results for a 10-nm film on a 10-nm substrate. Top row: acoustic phonons; bottom row: optical phonons. (a,d) Local temperature-oscillation amplitudes at the indicated heating frequencies. (b,e) Directional amplitudes at $\omega_H=0.001$~rad/ps. (c,f) Directional amplitudes at $\omega_H=10$~rad/ps. The interface is at $x=10$~nm.}
\label{fig:2ph_thin}
\end{figure}

Figure~\ref{fig:2ph_thin} presents the responses for a 10-nm film on a 10-nm substrate. At $\omega_H=0.001$~rad/ps, the acoustic temperature-oscillation amplitude changes gradually within each material and exhibits a pronounced discontinuity at the interface, as displayed in Fig.~\ref{fig:2ph_thin}(a). The corresponding forward- and backward-propagating populations, as shown in Fig.~\ref{fig:2ph_thin}(b), retain substantial amplitudes throughout both layers. The acoustic MFP exceeds the thickness of either layer, with $\mathrm{Kn}_{f,a}\approx3.20$ and $\mathrm{Kn}_{s,a}\approx1.98$, so both directional populations remain closely connected to the external reservoirs and interface. The optical response, by comparison, attenuates more appreciably within each layer, as shown in Fig.~\ref{fig:2ph_thin}(d). Specifically, its shorter MFPs, $2.25$ and $0.99$~nm, enable much stronger intralayer relaxation on this geometric scale.

Increasing the heating frequency changes the balance among local relaxation, propagation time, and the return of the reflected population. In the thin-film acoustic response, the amplitude profile develops strong nonmonotonic behavior at $\omega_H=1$ and $10$~rad/ps [Fig.~\ref{fig:2ph_thin}(a)]. The direction-resolved results at $10$~rad/ps [Fig.~\ref{fig:2ph_thin}(c)] show a sizable backward contribution in the film, alongside the forward population launched from the heated side. Their differently delayed temperature oscillations support the phase-dependent reinforcement and cancellation identified analytically in Section~\ref{sec:het_results}. In the optical population, by contrast, the spatial response is more strongly concentrated near the heated surface, as shown by Figs.~\ref{fig:2ph_thin}(d) and (f). Optical phonons have smaller MFPs and higher energy-storage capacity in the adopted two-population model, so their temperature signal relaxes over a shorter distance even while the acoustic field retains a substantial interfacial contribution.

\subsection{Thicker bilayer: attenuation and mode selectivity}

\begin{figure}[t]
\centering
\includegraphics[width=\linewidth]{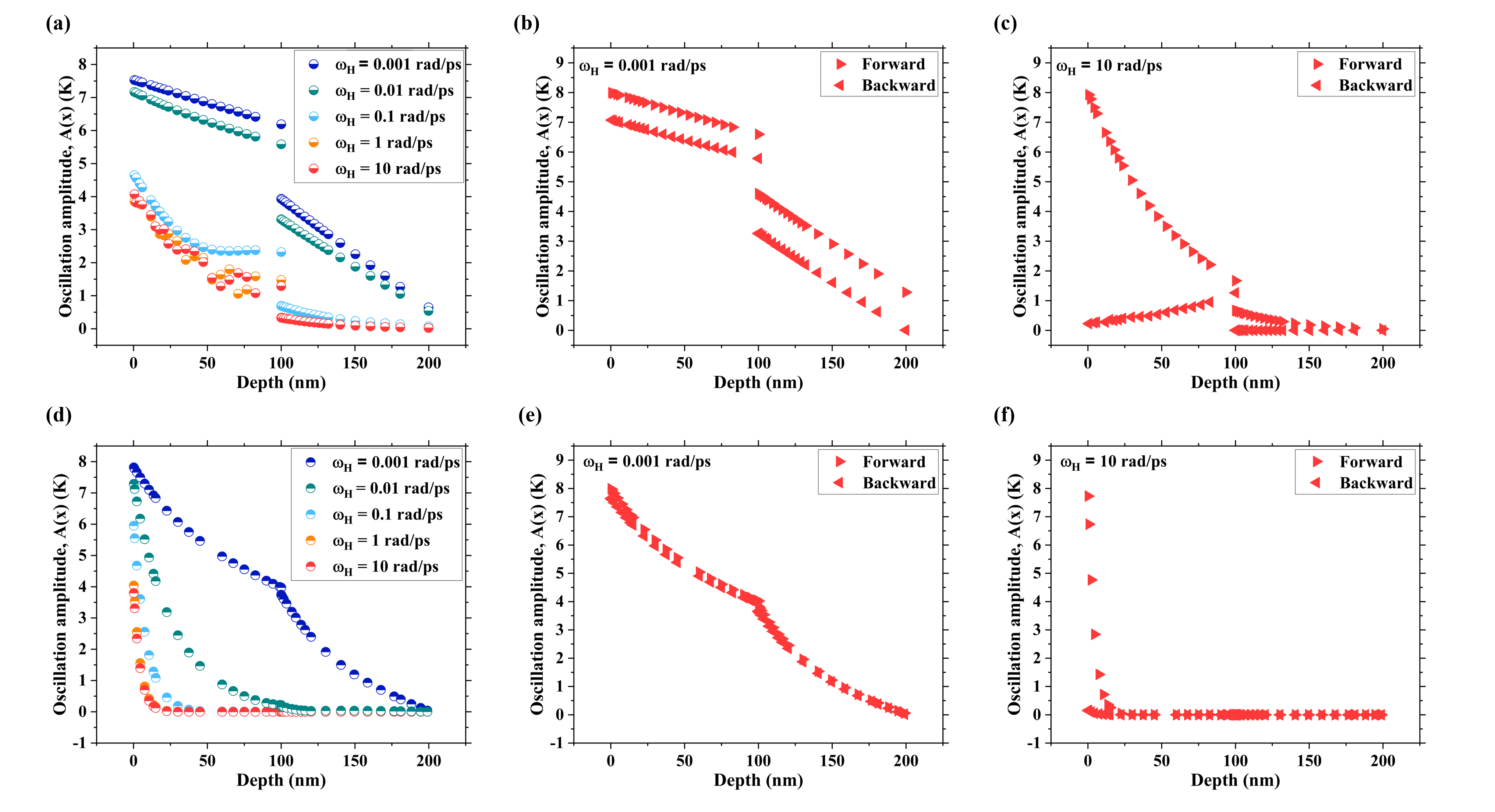}
\caption{Coupled acoustic--optical BTE results for a 100-nm film on a 100-nm substrate. Top row: acoustic phonons; bottom row: optical phonons. (a,d) Local temperature-oscillation amplitudes at the indicated heating frequencies. (b,e) Directional amplitudes at $\omega_H=0.001$~rad/ps. (c,f) Directional amplitudes at $\omega_H=10$~rad/ps. The interface is at $x=100$~nm.}
\label{fig:2ph_thick}
\end{figure}

Figure~\ref{fig:2ph_thick} shows the corresponding results when both layers are 100~nm thick. The increase in thickness changes the relation between geometry and intrinsic MFP. The acoustic Knudsen numbers decrease to approximately $0.320$ and $0.198$ in the film and substrate, respectively, while the optical Knudsen numbers fall to $0.0225$ and $0.0099$. Relative to the 10-nm structure, a greater fraction of the energy perturbation relaxes within each layer before reaching the next interface. This difference is evident in the frequency-resolved local amplitudes: Figs.~\ref{fig:2ph_thick}(a) and (d) show that the acoustic modulation extends farther into the structure, whereas the optical modulation becomes concentrated in a shallower region as frequency increases.

At the lowest frequency, both branches respond over much of the bilayer, but with markedly different spatial attenuation. The acoustic forward- and backward-population amplitudes evolve over the full sample depth [Fig.~\ref{fig:2ph_thick}(b)], whereas the optical profiles show stronger attenuation [Fig.~\ref{fig:2ph_thick}(e)]. At $10$~rad/ps, the acoustic forward population remains appreciable over the first layer and gives rise to a smaller but clearly resolved backward contribution near the interface [Fig.~\ref{fig:2ph_thick}(c)]. Their unequal amplitudes and propagation histories determine the modulation of the local acoustic field. The optical population instead attenuates steeply near the heated boundary, with only a weak backward signal over most of the structure, as displayed in Fig.~\ref{fig:2ph_thick}(f). Accordingly, the two populations exhibit distinct thermal penetration and phase responses under the same periodic excitation.

The comparison between Figs.~\ref{fig:2ph_thin} and \ref{fig:2ph_thick} establishes two complementary effects of thickness. A thinner layer promotes interaction between incident and reflected populations by reducing the propagation distance to the interface; a thicker layer provides more distance for scattering-induced attenuation and modal energy exchange before the interface is reached. Because the acoustic MFPs are much longer than the optical MFPs, the acoustic response retains greater sensitivity to layer thickness and interfacial return paths. Optical phonons, although contributing strongly to the volumetric heat capacity, primarily shape the local, rapidly attenuating component of the periodic temperature response. Such substantially different response of the two branches supplies an additional mechanism for nonequilibrium thermal energy redistribution in layered semiconductors.

\section{Effect of repeated interfaces in superlattices}
\label{sec:SL_results}

\begin{figure}[t]
\centering
\includegraphics[width=\linewidth]{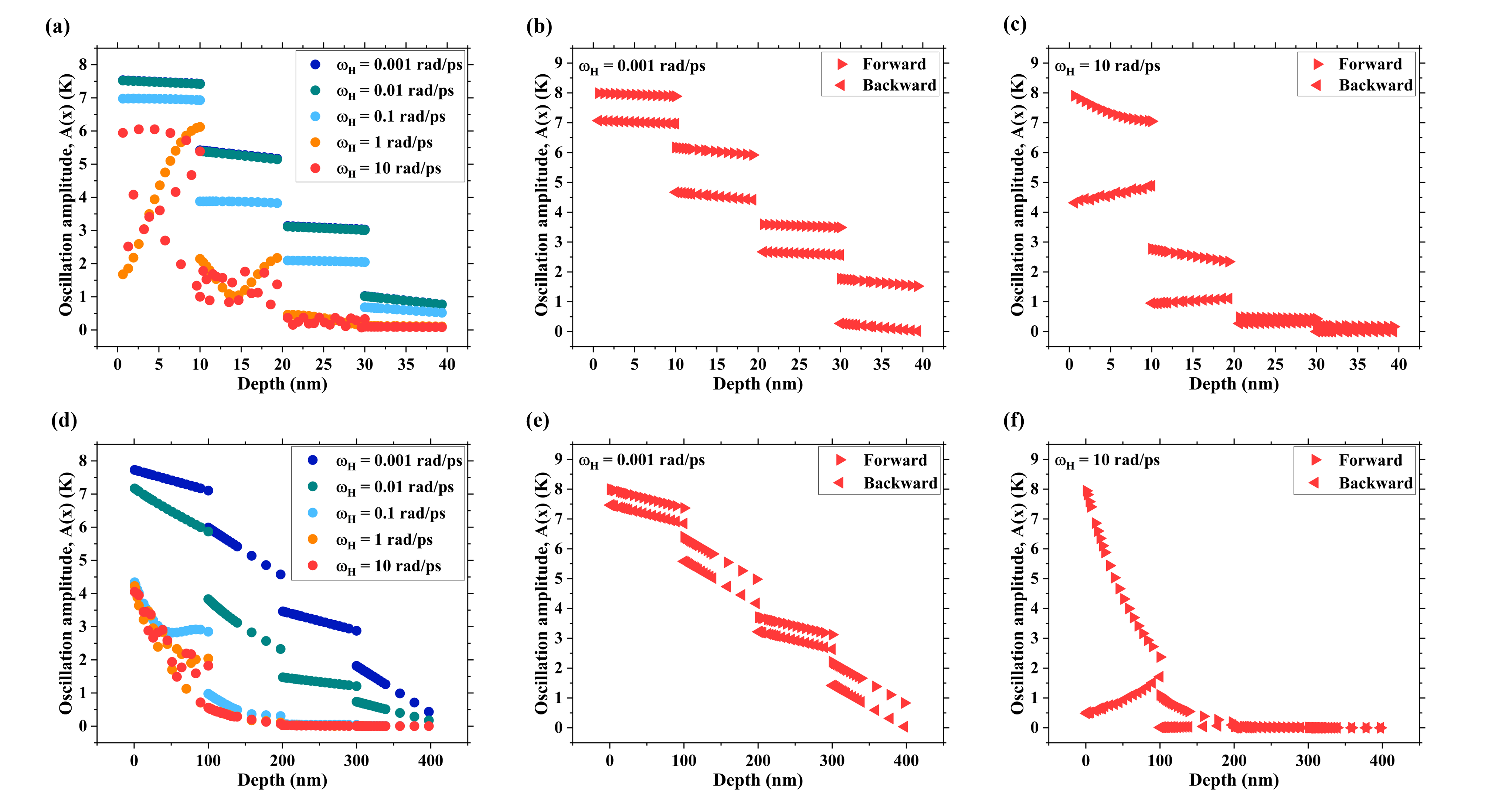}
\caption{One-population BTE temperature-oscillation amplitudes in four-layer superlattices with individual layer thicknesses of 10~nm (a--c) and 100~nm (d--f). (a,d) Local temperature amplitudes at different heating frequencies; (b,e) directional amplitudes at $\omega_H=0.001$~rad/ps; and (c,f) directional amplitudes at $\omega_H=10$~rad/ps.}
\label{fig:SL_4}
\end{figure}

We next examine how the dynamic transport mechanisms identified in the bilayer extend to an alternating four-layer superlattice. The single-population D1Q2 formulation isolates the roles of the spacing between interfaces, partial reflection and transmission, and phonon relaxation; individual layers are either 10 or 100~nm thick. Figure~\ref{fig:SL_4} presents the local temperature-oscillation amplitude together with the forward- and backward-population amplitudes. These observables distinguish the extent of thermal modulation within a layer from the redistribution of directional energy populations at successive interfaces.

As shown in Figs.~\ref{fig:SL_4}(a) and (d), at the lowest heating frequencies ($\omega_H=0.001$ and $0.01$~rad/ps), the modulation reaches all four layers, but its amplitude changes in two distinguishable ways. Discrete reductions occur at each interface, while the energy populations evolve continuously within each layer. In the 10-nm-layer stack, the local amplitude is nearly constant over much of each individual layer and its profile resembles a sequence of plateaus separated by interfacial jumps. In contrast, the 100-nm-layer stack exhibits appreciable intralayer attenuation in addition to the interfacial discontinuities. The directional data at $0.001$~rad/ps presented in Figs.~\ref{fig:SL_4}(b) and (e) show that the backward population is present throughout substantial portions of the stack. Thus, even where the local amplitude decreases smoothly, the underlying transport involves two oppositely directed populations rather than a purely unidirectional thermal flux.

The contrast between these geometries can be interpreted through the ratios of layer thickness $d$ to phonon mean free path $\Lambda_j=v_j\tau_j$. With the gray properties in Table~\ref{tab:phonon_properties_single}, $\Lambda_f\simeq41.8$~nm and $\Lambda_s\simeq28.0$~nm. The 10-nm layers therefore satisfy $d/\Lambda_f\simeq0.24$ and $d/\Lambda_s\simeq0.36$, whereas these ratios increase to approximately 2.39 and 3.57 for 100-nm layers. A modulation passing through a thin layer can encounter the next interface before its directional populations have substantially relaxed. In the thicker layers, a greater fraction of the disturbance relaxes before reaching the next interface, weakening the thermal modulation available for subsequent reflection and transmission. The competition between these two lengths, rather than interface number alone, determines how strongly adjacent interfaces are dynamically coupled.

Increasing the heating frequency adds a propagation-phase effect to this spatial attenuation. As shown in Fig.~\ref{fig:SL_4}(a), at $\omega_H=1$~rad/ps, the 10-nm structure displays a marked nonmonotonic response, including enhancement of the local oscillation amplitude within the first layer. Such enhancement represents constructive superposition of complex temperature perturbations and does not imply net energy generation. A backward-propagating population reflected by an interface accumulates a phase different from that of the incident forward-propagating population, so their average local temperature can increase or decrease with depth even as the individual populations are subject to scattering. Additional interfaces alter both the returning amplitude and the accumulated phase, giving the four-layer stack a sequence-dependent response absent from a simple description by an effective thermal penetration depth.

At $\omega_H=10$~rad/ps, the distinction becomes sharper. In the high-frequency D1Q2 limit, the characteristic separation of successive amplitude extrema is approximately $\Delta x\simeq\pi v_j/\omega_H$, corresponding to about 2.0~nm in the film material and 1.2~nm in the substrate material. These scales are smaller than the 10-nm individual layers, permitting several phase cycles between adjacent interfaces. Figure~\ref{fig:SL_4}(c) shows that appreciable counter-propagating populations remain in the near-surface layers of the short-period stack. However, the modulation decreases substantially after traversing successive interfaces, so its spatial oscillations are most pronounced where both populations retain appreciable amplitudes. The thicker-layer stack exhibits a different high-frequency regime: the disturbance is strongly attenuated within the first 100-nm layer, and the amplitudes transmitted to the deeper layers are much smaller, as displayed in Figs.~\ref{fig:SL_4}(d) and (f). In this case, adding distant interfaces has limited influence on the near-surface response because little periodically varying energy reaches them.

More generally, the phase accumulated over a layer is measured by $\omega_H d/v_j$, while scattering reduces the influence of a round-trip reflected component. For $\omega_H\tau_j\gg1$, the relative amplitude of a contribution returning across an additional distance $2d$ scales approximately as $\exp(-d/\Lambda_j)$, apart from the interface reflection coefficient. Consequently, reducing $d$ increases the visibility of reflections between successive interfaces, whereas increasing $\omega_H$ increases the number of phase cycles within a given layer. These two effects explain why spatially nonmonotonic modulation is prominent in the short-period structure while the high-frequency response of the thick-period structure is confined near the heated boundary. Simulation results on eight-layer superlattices, as shown in Supplementary Fig.~S3, follow the same qualitative trends, further supporting our conclusions.

Finally, we caution the readers that the interference considered here is specifically the phase-dependent superposition of harmonic temperature or energy-population perturbations, rather than microscopic interference of coherent lattice vibrations. The D1Q2 BTE evolves directional phonon populations and the phase $\arg\Theta_{j,\pm}$ describes their delay relative to the external heating cycle. It does not retain the phase of an individual atomic displacement or a phonon wavefunction. By contrast, coherent phonon effects in superlattices involve the wave phases and dispersions of lattice vibrations: periodicity can produce Bragg reflection and folded phonon bands, while coherent multiple scattering and structural disorder can produce localization-like transport signatures~\cite{simkin2000minimum,luckyanova2012coherent,ravichandran2014crossover,luckyanova2018localization,wu2025disordered,maranets2025mixing}. The present amplitude extrema therefore represent classical interference of driven nonequilibrium thermal fields. This distinction separates the modulation-frequency-controlled response examined here from coherence effects governed by microscopic phonon wavelengths and phase-preserving scattering.

\section{Conclusions}
\label{sec:conclusion}

We investigated the response of semiconductor film--substrate structures and superlattices to periodic surface heating through analytical Fourier and D1Q2 gray-BTE solutions, together with single- and coupled-population BTE simulations. The analytical comparison identifies a fundamental distinction: Fourier conduction gives monotonic attenuation of temperature-oscillation amplitude across a passive film, whereas the two-stream BTE supports spatially alternating extrema when the heating period approaches phonon relaxation and transit times. The nonmonotonic amplitude originates from phase-dependent superposition of forward- and backward-propagating phonon energy populations. The relative propagation phase determines reinforcement or cancellation, while the directional amplitudes and scattering attenuation determine the locations and visibility of the extrema.

The numerical results support this mechanism and establish its dependence on material and geometric scales. Increasing the film mean free path enhances the visibility of spatial modulation, while its characteristic spacing is controlled mainly by propagation velocity and heating frequency. The coupled acoustic--optical model reveals an additional hierarchy: long-MFP acoustic phonons carry the temperature modulation farther into the structure, whereas short-MFP optical phonons respond more locally and provide a distinct energy-storage channel. Four-layer superlattices demonstrate that repeated interfaces reshape the depth of the actively modulated region; short periods sustain interfacial interactions across several layers, while thick layers attenuate the rapid thermal disturbance before it reaches later interfaces. Together, these findings clarify how phonon propagation, relaxation, modal exchange, and interfacial scattering govern high-frequency thermal transport in layered semiconductors and provide a basis for interpreting and designing their dynamic thermal response.

\section*{Acknowledgments}
This work is supported by the National Science Foundation Thermal Transport Processes Program (Award No. 1953300).

\bibliographystyle{elsarticle-num} 
\bibliography{references}

\end{document}